\documentclass[11pt,a4paper]{article}
\usepackage[T1]{fontenc}
\usepackage[utf8]{inputenc}
\usepackage{lmodern,amsmath,amssymb,amsthm,booktabs,array}
\usepackage[margin=25mm]{geometry}
\usepackage{microtype}
\usepackage[hidelinks]{hyperref}
\usepackage{enumitem,longtable}
\setlist{nosep}
\newtheorem{theorem}{Theorem}[section]
\newtheorem{lemma}[theorem]{Lemma}
\newtheorem{proposition}[theorem]{Proposition}
\newtheorem{remark}[theorem]{Remark}
\newcommand{\F}{\mathbb F}

\newcommand{\T}{\mathcal T}
\newcommand{\W}{\mathcal W}
\newcommand{\Crk}{\operatorname{Crk}}
\title{A Computer-Assisted Lower Bound on the Distance from\\
Inversion to APN Permutations over $\F_{256}$}
\author{Shariq Murtuza\\
 \\
\texttt{murtuza.shariq@gmail.com}}
\date{}
\begin{document}
\maketitle
\begin{abstract}
Let $I(0)=0$ and $I(x)=x^{-1}$ for nonzero $x\in\F_{256}$.
We prove, with computer assistance, that every almost perfect nonlinear (APN)
permutation $F$ of $\F_{256}$ satisfies $d(F,I)\ge51$, where $d$ counts
changed lookup-table entries. An elementary argument forces at least 44 changes
in a distinguished 128-element set after normalization. A hypothetical APN
permutation at distance at most 50 can therefore change at most six inputs in
the complementary set. Fixed-input witnesses and permutation-output constraints
exclude all $\binom{128}{6}=5\,423\,611\,200$ padded exception sets.
Complete C and separately implemented C++ computations agree on every total,
and a Python audit replays every branch requiring propagation. An initial
Lean formalization establishes the elementary bounds and parts of the exclusion
framework, with explicit compiler trust for finite geometry checks.
Larger completed searches support candidate bounds 52 and 53, with complete
independent replay still outstanding. The exclusion concerns arbitrary APN
permutations near a fixed inverse map, without a restriction on modification
cycle structure.
\end{abstract}

\section{Introduction}\label{sec:introduction}
An almost perfect nonlinear function on a binary field has at most two
solutions to $F(x+a)+F(x)=b$ for each nonzero $a$ and each $b$. APN
permutations combine this differential property with the bijectivity required
of invertible substitution boxes. Their existence in even dimension is a
central question in the theory of vectorial Boolean functions, often called
the big APN problem. Hou~\cite[Theorem~2.3]{hou} proved that no APN permutation exists
in dimension four. Calderini, Sala and Villa~\cite{csv} later gave a
structural proof using restrictions on component functions.
In dimension six, Browning, Dillon, McQuistan and Wolfe~\cite{bdmw}
constructed an APN permutation. Dillon's 2009 Dublin presentation
credits Adam Wolfe with showing that the Kim map is CCZ-equivalent
to an APN permutation~\cite[PDF pp.~61--63]{dillon2009}.
The search for corresponding constructions in
larger even dimensions motivates quantitative obstructions to particular
construction strategies.

Inversion is a natural reference. Nyberg~\cite{nyberg} established its
low differential uniformity, equal to four in even dimension. This makes
inversion a starting point for constructing permutations with favourable
differential properties. The local question considered here is how many
entries of its table must change before the resulting permutation can be APN.
A lower bound quantifies the size of the modification required by every such
construction, including modifications with unrestricted cycle structure.

Write $K=\F_{256}$ and define
\[
 I(0)=0,\qquad I(x)=x^{-1}\quad(x\ne0),\qquad
 d(F,H)=|\{x\in K:F(x)\ne H(x)\}|.
\]
This entry distance distinguishes functions whenever their field-valued outputs
differ. Our main result is the following.
\begin{theorem}\label{thm:main}
Every APN permutation $F\colon K\to K$ satisfies $d(F,I)\ge51$.
\end{theorem}
The theorem excludes the entry-distance ball of radius 50 around $I$.
The existence of an APN permutation elsewhere, and sharpness of the bound,
remain separate mathematical questions.

The proof has an algebraic reduction and a finite verification. A counting
argument first forces 44 changes in a distinguished set $P$ of size 128.
After a distance-preserving normalization, every hypothetical counterexample
belongs to a branch fixing inversion on all but six inputs in $U=K\setminus P$.
Fixed-input triples forbid candidate outputs, and singleton domains force
further unchanged inputs. The computational assertion is stated precisely in
Proposition~\ref{prop:finite}. Complete C and separate C++ computations
reproduce its exclusion counts, while a Python audit replays all propagation
cases. Sections~\ref{sec:counting}--\ref{sec:forcing} justify the reduction
and rules, and Section~\ref{sec:computation} specifies the verification.

Fixed-input modification filtering is established prior work~\cite{bchk}.
The contribution here is the lower bound of 51 obtained by combining that
viewpoint with the inverse-specific reduction, permutation-output restrictions,
and complete finite verification. Section~\ref{sec:related} compares the result
with inverse modifications and Carlitz-rank bounds. The larger candidate results
are reported in Section~\ref{sec:extensions}, and the initial formalization
appears in Section~\ref{sec:lean}.

\section{Triple classes and an elementary bound}\label{sec:counting}
Addition in $K$ is in characteristic two.

\begin{lemma}[Four-point criterion]\label{lem:four}
A function $F:K\to K$ is APN if and only if there are no four distinct
elements $a,b,c,x\in K$ such that
\[
 a+b+c+x=0,\qquad F(a)+F(b)+F(c)+F(x)=0.
\]
\end{lemma}
\begin{proof}
Such a four-set provides two distinct unordered pairs
$\{a,b\}$ and $\{c,x\}$ with the same nonzero input difference and
the same output difference. The derivative equation consequently has
at least four solutions. Conversely, four solutions to one derivative
equation give two disjoint pairs of this form. This is the usual
four-point characterization, also discussed in~\cite{anbar}.
\end{proof}

For each $t\in K$, define
\[
 \T_t=\bigl\{\{a,b,c\}\subset K^*:a,b,c\text{ distinct},\quad
        a+b+c=0,\ I(a)+I(b)+I(c)=t\bigr\}.
\]
\begin{lemma}\label{lem:classes}
The triples in each $\T_t$ are pairwise disjoint. Moreover,
\[
 |\T_0|=85,\qquad |\T_t|=42\quad(t\ne0).
\]
For $t\ne0$, the input $t^{-1}$ belongs to no triple in $\T_t$.
\end{lemma}
\begin{proof}
There are $255\cdot254/6=10\,795$ unordered triples of distinct
nonzero elements with sum zero. To see disjointness within a class,
fix $a$ in a triple and use $b+c=a$. Then
\begin{equation}\label{eq:product}
 t=\frac1a+\frac{a}{bc}.
\end{equation}
If $t=1/a$ there is no solution. Otherwise this equation uniquely
determines $bc$, so $b,c$ are the roots of a fixed quadratic
$X^2+aX+bc$. Thus at most one unordered pair $\{b,c\}$ is possible.
This also proves that $t^{-1}$ cannot occur when $t\ne0$.

For $t=0$, substituting $c=a+b$ yields $a^2+ab+b^2=0$.
Hence $b/a$ is one of the two nontrivial cube roots of unity in
$\F_4$. The triples are exactly the sets $a\F_4^*$, of which
there are $255/3=85$. They partition $K^*$.
For $t\ne0$, multiplying every input in a triple of $\T_1$ by
$t^{-1}$ gives a bijection onto $\T_t$. The remaining
$10\,795-85$ triples are therefore equally distributed across
the 255 nonzero classes, giving 42 in each.
\end{proof}

\begin{proposition}\label{prop:44}
Every APN function $F$ of $K$ satisfies $d(F,I)\ge43$.
If $F$ is an APN permutation, then $d(F,I)\ge44$.
If $F$ is APN and $F(0)=0$, then $d(F,I)\ge85$.
\end{proposition}
\begin{proof}
Put $t=F(0)$. Every triple in $\T_t$ contains an input at which
$F$ differs from $I$; otherwise the triple together with 0 violates
Lemma~\ref{lem:four}. When $t=0$, the 85 disjoint triples give
the assertion for maps fixing zero. When $t\ne0$, input 0 changes, and the 42
disjoint triples require 42 further changes, proving the 43-change bound for an arbitrary APN function.
If $F$ is a permutation,
$F(t^{-1})\ne t=I(t^{-1})$: output $t$ is already used at input 0.
By Lemma~\ref{lem:classes}, this is an additional input outside those
triples. The total is at least $1+42+1=44$.
\end{proof}

The $t=0$ geometry is the standard inverse-flat observation, also
stated explicitly in Bellini's Proposition 3~\cite{bellini}.
Its 85-change consequence above uses the condition $F(0)=0$.
Changing input 0 itself can destroy all those original flats, so their
number alone does not give an unconditional 85-change bound.

\begin{remark}[General even-dimensional count]\label{rem:general}
Let $F$ be an APN permutation of $\F_q$, where $q=2^n$ and $n\ge4$ is
 even. There are $(q-1)(q-2)/6$ nonzero zero-sum triples,
$(q-1)/3$ in class zero, and $(q-4)/6$ in each nonzero class.
Disjointness and the additional changed inputs 0 and $F(0)^{-1}$
therefore give
\[
 d(F,I)\ge
 \begin{cases}
 (q-1)/3,&F(0)=0,\\
 (q+8)/6,&F(0)\ne0.
 \end{cases}
\]
Since $q\ge16$, this proves the unconditional elementary bound
$d(F,I)\ge(q+8)/6$. In dimension eight this is 44.
\end{remark}

\section{Exhaustive reduction to six exceptions}\label{sec:reduction}
Suppose, toward a contradiction, that $F$ is an APN permutation with
$d(F,I)\le50$. Proposition~\ref{prop:44} implies $t=F(0)\ne0$.
Replace $F$ by
\begin{equation}\label{eq:normal}
 G(x)=t^{-1}F(t^{-1}x).
\end{equation}
Input and output multiplication by a nonzero field element preserve
APN and bijectivity. Since
$t^{-1}I(t^{-1}x)=I(x)$, including at zero, they preserve distance
from $I$. Finally $G(0)=1$. We rename $G$ as $F$.

Define
\begin{equation}\label{eq:partition}
 P=\{0,1\}\cup\bigcup_{T\in\T_1}T,\qquad U=K\setminus P.
\end{equation}
Lemma~\ref{lem:classes} gives $|P|=|U|=128$. All 44 mandatory
changes from Proposition~\ref{prop:44} lie in $P$. Thus at most six
inputs of $U$ change.

\begin{lemma}[Branch coverage]\label{lem:coverage}
Every normalized counterexample to Theorem~\ref{thm:main} belongs to
at least one of the branches indexed by $E\in\binom U6$, where branch
$E$ imposes only
\begin{equation}\label{eq:branch}
 F(0)=1,\qquad F\text{ is an APN permutation},\qquad
 F(x)=I(x)\quad(x\in B_0:=U\setminus E).
\end{equation}
\end{lemma}
\begin{proof}
Extend the set of actually changed inputs in $U$, whose size is at
most six, to a six-element set $E\subset U$. Then every input of
$U\setminus E$ is unchanged. The branch allows arbitrary values on
$P\cup E$, subject to APN and bijectivity, so it includes the putative
counterexample. In particular, no assumption that all six inputs in
$E$ change is needed.
\end{proof}

The branches deliberately omit the original total-distance constraint.
Excluding these larger classes is sufficient. There are
\[
 \binom{128}{6}=5\,423\,611\,200
\]
branches, each with 122 initially fixed inputs and 134 free inputs.

\section{Sound exclusion and propagation rules}\label{sec:forcing}
Let $B\subseteq K$ be a set on which $F=I$ has already been proved,
and let $A=K\setminus B$. Bijectivity implies
\begin{equation}\label{eq:outputs}
 F(A)=K\setminus I(B)=I(A)=:S_B.
\end{equation}
For $x\in A$ define the witness-forbidden set
\[
 \W_B(x)=\{I(a)+I(b)+I(c):a,b,c\in B\text{ distinct},\ a+b+c=x\}.
\]
The four inputs $a,b,c,x$ are distinct because $x\notin B$.

\begin{lemma}[Witness exclusion]\label{lem:witness}
For every $x\in A$, a function satisfying the branch assumptions
must have $F(x)\in S_B\setminus\W_B(x)$.
\end{lemma}
\begin{proof}
Equation~\eqref{eq:outputs} gives the output restriction. Any assignment
$F(x)=I(a)+I(b)+I(c)$ certified by a witness in $B$ contradicts
Lemma~\ref{lem:four}, since $F=I$ on those three inputs.
\end{proof}

While inputs 0 and 1 remain free, use the domains
\begin{equation}\label{eq:domains}
 D_B(x)=
 \begin{cases}
   (S_B\setminus\W_B(0))\cap\{1\},&x=0,\\
   (S_B\setminus\W_B(1))\setminus\{1\},&x=1,\\
   S_B\setminus\W_B(x),&x\notin\{0,1\}.
 \end{cases}
\end{equation}
The restriction at 1 follows from $F(0)=1$ and injectivity.
Other restrictions from that known assignment could also be imposed;
the implementation uses precisely the weaker domains above.

\begin{lemma}[Propagation]\label{lem:propagation}
Each of the following operations is sound:
\begin{enumerate}[label=(\roman*)]
\item Exclude a branch if any $D_B(x)$ is empty.
\item If $D_B(x)=\{I(x)\}$, add $x$ to the fixed set $B$.
\item Exclude a branch if $B$ contains a triple of $\T_1$.
\end{enumerate}
Newly fixed inputs may be added simultaneously before recomputing
$S_B$ and $\W_B$.
\end{lemma}
\begin{proof}
The domains contain every permissible actual output, by
Lemma~\ref{lem:witness} and the normalization. An empty domain is
impossible, and a singleton inverse domain proves an unchanged input.
Simultaneous additions are all consequences of the same previous fixed
set and preserve the invariant $F=I$ on $B$. A fixed triple of $\T_1$
together with input 0 contradicts $F(0)=1$ and
Lemma~\ref{lem:four}. A fixed input 0 or 1 likewise contradicts the
normalization or injectivity, respectively, and is also grounds for
exclusion.
\end{proof}

\subsection{A sufficient first-round test}
For most branches no iterative computation is needed. With
$B_0=U\setminus E$ and $S_0=I(P\cup E)$, test whether some
$T\in\T_1$ satisfies
\begin{equation}\label{eq:first}
 \text{for every }x\in T\text{ and every }v\in S_0\setminus\{I(x)\},
 \quad v\in\W_{B_0}(x).
\end{equation}
If an admissible $F$ existed, every input of $T$ would then equal its
inverse value, contradicting the mandatory-triple condition.
This is sound even if $I(x)$ is also forbidden, because that gives an empty
domain and hence a contradiction already. The test need not establish
that the inverse value is actually allowed.

For efficient evaluation, precompute all distinct triples in $U$ whose
input sum lies in $P$, grouped by input sum $x$ and inverse-output sum
$v$. A precomputed triple is a witness in $B_0$ exactly when it avoids
$E$. The implementations store 173\,376 such triples. This table
changes evaluation time, not the logical test.

\section{Finite verification}\label{sec:computation}
\subsection{Representation and enumeration}
All artifact computations represent $K$ as
\[
 \F_2[z]/(z^8+z^4+z^3+z+1).
\]
A byte $b_0+2b_1+\cdots+128b_7$ represents
$b_0+b_1z+\cdots+b_7z^7$; addition is bitwise XOR.
The modulus is encoded by \texttt{0x11b}.
The field representation fixes the byte encoding used in the computation.
The partition $P\cup U$ and all triple classes are rebuilt from the
field operations. The main computation enumerates all six-subsets of
increasingly ordered $U$; it uses no symmetry reduction.

\begin{proposition}[Finite assertion]\label{prop:finite}
Of the six-subsets of $U$, exactly $5\,420\,851\,008$ satisfy the first-round test~\eqref{eq:first}.
Every one of the remaining $2\,760\,192$ branches is excluded by
iterating the propagation rule of Lemma~\ref{lem:propagation}.
No branch remains unresolved.
\end{proposition}

\noindent\emph{Computational verification.}
The C scan and the separately implemented C++ recomputation both cover
every raw six-subset and obtain the exact counts above. Their
representations, enumeration and exclusions are described below.
The recorded Python audit checks all certificate records structurally,
replays every propagation case using independently rebuilt field
arithmetic and witnesses, and replays 200 sampled first-round cases.
The full C++ computation supplies the complete implementation
cross-check that the sampled Python audit alone does not provide.
Table~\ref{tab:counts} also records smaller exhaustive regressions.
The two compiled implementations agree on every displayed total.
\hfill$\square$

\begin{table}[ht]
\centering
\caption{Complete raw subset counts, independently reproduced by C and
C++. Here $k$ is the padded exception-set size and the resulting
entry-distance lower bound is $45+k$.}\label{tab:counts}
\begin{tabular}{@{}rrrrr@{}}
\toprule
$k$ & Subsets & First round & Propagation & Unresolved\\
\midrule
4 & 10\,668\,000 & 10\,667\,998 & 2 & 0\\
5 & 264\,566\,400 & 264\,561\,256 & 5\,144 & 0\\
6 & 5\,423\,611\,200 & 5\,420\,851\,008 & 2\,760\,192 & 0\\
\bottomrule
\end{tabular}
\end{table}

\begin{proof}[Proof of Theorem~\ref{thm:main}]
A counterexample at distance at most 50 has $F(0)\ne0$ by
Proposition~\ref{prop:44}. Normalize it by~\eqref{eq:normal}.
Lemma~\ref{lem:coverage} places it in a branch indexed by a six-subset
of $U$. Proposition~\ref{prop:finite}, using the sound rules of
Section~\ref{sec:forcing}, excludes every such branch. This contradiction
proves the theorem.
\end{proof}

\subsection{Separate implementations and coverage checks}
The C search uses shift-and-reduce multiplication and brute-force
inversion. It precomputes witnesses by enumerating triples in $U$
and enumerates raw exception sets in lexicographic rank intervals.
Each branch records one byte: values 0--41 select a triple satisfying
\eqref{eq:first}; 254 records a propagation exclusion and 255 denotes
an unresolved branch. Propagation records contain the exception set,
rank, successive simultaneous fixed-input additions and the final
contradiction. Chunks are compressed and committed only after completion.
Hashes, source fingerprints, byte counts and selector counts support
resumption and detect accidental changes.

The C++ program implements the same reduction separately. It computes
multiplication by polynomial convolution followed by reduction and
inversion by exponentiation. It reconstructs witnesses by solving
$c=x+a+b$ for each input $x\in P$ and pair $a<b$ in $U$.
It traverses candidate triples, points and outputs in a different order.
Its propagation directly deletes forbidden values from 256-bit domains.
It reads neither the C certificates nor their exclusion choices.

The C++ enumeration fixes the first two indices $i<j$ of a sorted
six-subset of $U$ and enumerates its remaining four indices. Using
zero-based indices, the valid prefixes satisfy $0\le i<j\le123$.
There are $\binom{124}{2}=7\,626$ prefixes. Each prefix must cover
exactly $\binom{127-j}{4}$ subsets, and the driver requires
\[
 \sum_{j=1}^{123}\sum_{i=0}^{j-1}\binom{127-j}{4}
 =\binom{128}{6}.
\]
Every expected prefix must occur exactly once. The recorded group
counts sum to the total in Proposition~\ref{prop:finite}.

Both programs check the triple counts and partition sizes.
The C scanner checks disjointness and avoidance of the old preimage
for $\T_1$, the class used after normalization. The C++ checker verifies
disjointness for every class and the old-preimage condition for every
nonzero class. Each exclusion rule has the
mathematical justification in Section~\ref{sec:forcing}. These are
separate software implementations of a shared mathematical reduction.
A fresh run recomputes the finite assertion. Checkpoint summaries and source
hashes support coverage auditing and byte identification, while correctness
also depends on the stated reduction and implemented exclusion rules.

\subsection{Recorded runs and verification criteria}
The recorded C++ build used GCC 13.1.0. The C++ and C summaries for
$k=6$ report 978.25 and 2\,911.06 seconds, respectively, for their
final invocations. These counters exclude any work from earlier invocations.
The Python
audit replayed all 2\,760\,192 propagation cases and 200 sampled first-round
cases in 38\,384.01 seconds. These are individual execution observations.

Acceptance of a complete replay requires every expected prefix exactly once,
the exact binomial count for each prefix, agreement with the total in
Table~\ref{tab:counts}, and zero unresolved cases. The separate C++ checker
rebuilds the finite geometry and evaluates each exclusion directly. The
artifact's record checker additionally validates source identities and saved
coverage summaries. Reproduction commands and the distinction between these
two checks appear in Section~\ref{sec:reproducibility}.

\section{Relation to prior work}\label{sec:related}
Budaghyan, Carlet, Helleseth and Kaleyski~\cite{bchk} develop modification
filtering from fixed values of an arbitrary reference function. A fixed triple
$a,b,c$ with $a+b+c=x$ forbids $I(a)+I(b)+I(c)$ at $x$ in our specialization.
Writing $h=a+b$ gives $c=x+h$ and forbidden value
$I(a)+I(a+h)+I(x+h)$. The permutation-output restriction and the inverse-specific
44-change reduction determine the finite search studied here.

Jeong, Koo and Kwon~\cite{jkk}, Theorem 4.12 and Remark 4.9 in their
preprint, exclude APN permutations when the exceptional-pole count is less than
$2^{n-1}/3$. In particular, their necessary Carlitz-rank threshold at dimension
eight is 43. For a comparison in entry distance, write $F=\tau\circ I$,
$d=|\operatorname{supp}(\tau)|=d(F,I)$ and let $m$ count the nontrivial
cycles of $\tau$. The representation recalled in Anbar, Kalayc\i{} and
Topuzo\u{g}lu~\cite[Section~4.1, Theorem~4]{anbar} gives
\[
 \Crk(F)\le
 \begin{cases}
 d+m-1,&0\in\operatorname{supp}(\tau),\\
 d+m+1,&0\notin\operatorname{supp}(\tau).
 \end{cases}
\]
Since $m\le\lfloor d/2\rfloor$, combining this representation with rank at
least 43 gives the generic necessary condition $d\ge28$. In the normalized
case $F(0)=1$, it gives $d\ge30$. The elementary bound 44 is stronger than
these particular translated inequalities. These comparisons concern the stated rank threshold and cycle representation.

Mihaila and Thornburgh~\cite{mt} interpret distance bounds between APN functions
through graph exclude multiplicities and Sidon sets. Their inverse-function
Theorem 1.3 assumes odd dimension, whereas the present reference is inversion
in dimension eight. Anbar et al. also study APN-defect and inverse modifications.
APN-defect measures differential behaviour, while $d(F,I)$ here measures
changed entries. Budaghyan, Kaleyski, Riera and St\u{a}nic\u{a}~\cite{swapping}
characterize how swapping outputs changes the partial-APN spectrum of inversion.
For $n\ge5$, Kaleyski~\cite[Proposition~26]{kaleyski} rules out
obtaining an APN function by swapping the outputs of a power function
at inputs 0 and 1. This case applies directly to $I$, since $I(x)=x^{254}$ on
all of $K$. Our question allows any rearrangement of the changed outputs.
Theorem~\ref{thm:main} excludes every permutation at distance at most 50
from $I$, regardless of the cycle structure of that rearrangement.
Bellini~\cite{bellini} studies
inverse flats, transpositions and local search, providing additional context
for experiments near inversion.

\section{Larger computational exclusions}\label{sec:extensions}
The same reduction gives a sequence of finite obligations. For $0\le k\le40$,
a hypothetical APN permutation with $d(F,I)\le44+k$ has nonzero value at
zero and changes at most $k$ inputs in $U$ after normalization. Padding to a
$k$-set gives the following implication.
\begin{proposition}\label{prop:ladder}
If every branch indexed by $E\in\binom Uk$ is excluded by sound necessary
conditions, then every APN permutation satisfies $d(F,I)\ge45+k$.
\end{proposition}
\begin{proof}
Every hypothetical counterexample belongs to a padded branch, by the argument
of Lemma~\ref{lem:coverage}. The inequality $44+k<85$ ensures that the
normalization applies. Exclusion of every branch gives a contradiction.
\end{proof}

Complete optimized runs have been recorded for $k=7$ and $k=8$, as shown
in Table~\ref{tab:large}. Both use first-round witnesses and unchanged-value
propagation. The stronger fallback has zero recorded exclusions at these levels.
\begin{table}[ht]
\centering\small
\caption{Completed larger runs. The bounds remain candidates pending complete
separate replay. All exclusion counts are weighted by orbit size.}\label{tab:large}
\begin{tabular}{@{}lrr@{}}\toprule
Quantity & $k=7$ & $k=8$\\\midrule
Candidate bound & 52 & 53\\
Representatives & 11\,815\,724\,400 & 178\,712\,911\,104\\
Weighted coverage & 94\,525\,795\,200 & 1\,429\,702\,652\,400\\
First exclusion & 94\,021\,010\,392 & 1\,386\,590\,146\,643\\
Propagation exclusion & 504\,784\,808 & 43\,112\,505\,757\\
Unresolved & 0 & 0\\\bottomrule
\end{tabular}
\end{table}
The $k=7$ run uses CPU enumeration. The $k=8$ run uses CPU first-round
filtering and batched CUDA propagation, incorporating 75 completed CPU
prefixes. Its final invocation used 32 CPU workers and eight NVIDIA
A100-SXM4-80GB devices and took 74\,100.72 seconds. That time excludes
earlier invocations and computation of the imported prefixes.

Each run processes lexicographically least representatives under Frobenius,
assigns the actual orbit weight, and requires both the raw binomial total
and the independently computed Burnside representative count. The symmetry
argument and audit scope are given in Appendix~\ref{app:largeaudit}.
The $k=7$ independent sample covered 6\,188 raw branches, including 13
propagation cases also checked in Python. The $k=8$ separate replay covered
256\,116 raw branches across four prefixes. The larger finite assertions
therefore have complete optimized execution records and partial separate
replay. Complete independent replay of these levels is outstanding, and
Theorem~\ref{thm:main} uses the fully cross-checked $k=6$ assertion.

\section{Formalization and reproducibility}
\subsection{Initial Lean formalization}\label{sec:lean}
An initial Lean 4 formalization establishes the bounds 43 for APN functions,
44 for APN permutations, and 85 for APN maps fixing zero in the explicit byte
model. It also proves the four-point exclusion rule, witness value deletion
and normalized exception-set coverage. The APN predicate uses derivative
solution counts, and distance counts entries differing from the displayed
inverse table. A fresh build using Lean 4.19.0 and mathlib revision
\texttt{c44e0c8ee63ca1664509\allowbreak22a373c7409c5d26b00b}
completed successfully, including theorem-signature and axiom checks.
The finite geometry proofs use \texttt{native\_decide}, adding
\texttt{Lean.ofReduceBool} compiler trust to the standard axioms. The
four-point and fixed-triple soundness theorems use only the standard axioms.
The computer-assisted bound of 51 in Theorem~\ref{thm:main} has no
complete Lean proof in this development.
The abstract-field equivalence, normalization bridge and complete larger-level
exclusions remain formalization tasks. The formal 53-bound statement carries
normalization and eight-exception exclusion as explicit hypotheses.

\subsection{Reproduction}\label{sec:reproducibility}
The verification materials preserve the C scanner, separate C++ checker,
Python auditor, complete prefix summaries and build metadata. The C++
checker rebuilds field arithmetic and witnesses and performs a fresh exhaustive
scan. From the extracted \texttt{APN51\_Referee} directory, a six-exception replay is run as
\begin{verbatim}
python3 full_check/full_check.py --k 6 --workers 1 --out fresh_k6
\end{verbatim}
Select a worker count within the available CPU capacity. The driver
targets Linux and requires Python 3.9 or newer and a C++17-capable
\texttt{g++} on the search path. Acceptance requires successful
completion, every expected prefix, the exact Table~\ref{tab:counts} totals,
and zero unresolved cases. Completed prefixes are reused on resume when the
source and configuration identities match. From that same package root, the
record-only check is
\begin{verbatim}
python3 verify_records.py
\end{verbatim}
It validates saved identities and totals. A fresh exhaustive run supplies the
individual exclusion computations. The separate C and Python instructions
specify choice-file generation and propagation-trace replay.

From the \texttt{replay/} subdirectory, the separate checker supports
\begin{verbatim}
python3 -u run_replay.py --k 7 --workers 4 --out raw_k7
python3 -u run_replay.py --k 8 --workers 4 --out raw_k8
\end{verbatim}
Adjust the worker count to the CPU allocation. Each command uses a separate output directory. A complete result must have
zero unresolved cases and the exact raw total of its level. This raw replay
also checks all regions represented by imported CPU prefixes. The Lean
package records its pinned dependencies and includes build and axiom audits.

\section{Discussion and future work}\label{sec:ongoing}
Theorem~\ref{thm:main} gives an explicit exclusion radius around inversion.
The finite reduction treats all ways of changing at most 50 entries, while
the branch tests exploit fixed values and permutation-output constraints.
An APN permutation attaining distance 51 would require a separate construction.

Further exploration will pursue complete independent verification of the
larger recorded exclusions, compact certificates for residual branches, and
algebraic explanations of the propagation cases. The growth factor from
$k=8$ to $k=9$ is
\[
 \frac{\binom{128}{9}}{\binom{128}{8}}=\frac{120}{9}.
\]
The number of surviving first-round branches and the cost of closure also
influence runtime. Performance forecasts require representative measurements
of the intended checker and hardware. A later stalled branch would identify
where stronger necessary conditions or further search are needed.

Additional valid symmetries and structural classifications of exception sets
may reduce the finite work. Formalization can strengthen the connection
between the mathematical reduction and executable certificate checking.
The general even-dimensional count in Remark~\ref{rem:general} also suggests
analogous questions over other fields. The present normalization ladder
requires $44+k<85$, so levels $k\ge41$ require additional treatment of
maps fixing zero.

\section*{Declarations}
\paragraph{Funding   support.}
This work was supported in part by a grant of access to OpenAI models through the ChatGPT for Academic Researchers program.

\paragraph{Competing interests.}
The author declares no financial or non-financial competing interests.

\paragraph{Code and data availability.}
For access to the two verification archives, please contact the author.
The archive \texttt{APN51\_Referee.zip} contains the
source code, verification instructions, all 7\,626 six-exception prefix
summaries, the separate raw replay checker and the Lean project.
The C scanner can regenerate the large choice and trace files omitted
from the archive. The standalone C++ checker needs only the source
and finite-field specification. The archive
\texttt{APN\_Candidate\_Records.zip} contains the optimized sources,
execution records and an audit script for the two candidate bounds.

\paragraph{AI assistance.}
OpenAI ChatGPT assisted with mathematical exploration, proof development,
Python, C++ and CUDA software, the Lean formalization, manuscript drafting
and computational review.
ChatGPT supplied an earlier C checker and review, and later
extended that checker into the C search kernel.

\clearpage
\appendix
\section{A smaller regression example}\label{app:trace}
For the four-exception regression ($k=4$), the two first-round exceptions
are $\{24,72,165,245\}$ and $\{87,91,231,235\}$, which form one
Frobenius orbit. This example illustrates the propagation mechanism used at larger levels.
For $E_0=\{24,72,165,245\}$, start from $B_0=U\setminus E_0$.
The first round of~\eqref{eq:domains} forces the following 64 inputs
to remain equal to inversion:
\begin{center}
\begin{tabular}{rrrrrrrr}
2&4&13&16&22&27&29&30\\
31&35&36&39&40&42&44&48\\
53&57&60&62&64&71&77&81\\
85&89&94&96&99&101&105&112\\
117&119&121&122&134&140&142&152\\
157&166&172&177&179&181&185&190\\
193&201&206&208&211&214&220&226\\
228&236&239&241&247&250&254&255
\end{tabular}
\end{center}
After adding these inputs, $|B|=188$ and $|I(K\setminus B)|=68$.
The recomputed domain $D_B(1)$ is empty. The JSON trace records the
same sorted list and the contradiction string. A replay recomputes the
witnesses supporting these steps; the list alone is not an independent
proof of the singleton-domain assertions.

\section{Symmetry coverage and audit of the larger runs}\label{app:largeaudit}
For $0\le j<8$, the maps $\phi_j(x)=x^{2^j}$ fix 0 and 1, commute with
inversion and preserve $P$, $U$ and $\T_1$. Conjugation by $\phi_j$
transports the branch for $E$ to that for $\phi_j(E)$ and preserves APN,
bijectivity and entry distance. One canonical representative therefore
suffices per orbit, with weight eight divided by its stabilizer size.

A selected prefix $R$ can be pruned if some sorted image is lexicographically
smaller. In any completion, the first $|R|$ entries of the image are
componentwise no greater than that sorted prefix image, so the completion
also has a smaller image. The enumeration checks canonical leaves and sums
their actual orbit weights. Complete weighted coverage requires
$\binom{128}{k}$, and Burnside's lemma gives an independent representative
count. If $\mathcal C_j$ is the cycle decomposition on $U$, this is
\[
 N_k=\frac18\sum_{j=0}^7[z^k]\prod_{C\in\mathcal C_j}(1+z^{|C|}).
\]
At $k=8$ the eight fixed-subset counts are
\[
 (1\,429\,702\,652\,400,16,496,16,635\,376,16,496,16),
\]
whose average is $178\,712\,911\,104$. This total includes short orbits.

The $k=8$ record audit checked database integrity and all 400\,739 saved
records. A separate Python calculation rebuilt the field partition,
Frobenius actions and all 403\,851 planned tasks. The 75 imported prefixes
replace 3\,187 tasks, and 400\,664 new records cover the remainder.
Every planned task is accounted for once. The imported records contribute
3\,186\,885\,811 representatives and 25\,495\,073\,384 weighted cases.
Summing the records reproduces every final counter in Table~\ref{tab:large}.
Source hashes and final execution reports also agree.

\subsection{Raw sample replay and orbit weighting}
Table~\ref{tab:samples} distinguishes raw subsets tested inside a prefix
from the complete orbits represented by canonical subsets encountered there.
The separate checker enumerated all 256\,116 raw subsets in the four prefixes.
A further raw replay using the C++ checker of Section~\ref{sec:computation}
excluded 248\,055 on the first test and 8\,061 by propagation.
These counts sum to the raw sample size.
Among them, 136\,087 subsets were canonical representatives. Each sampled
representative has orbit size eight. Their complete orbits contain
$8\cdot136\,087=1\,088\,696$ subsets, including subsets outside the tested
prefixes. The two weighted exclusion columns count the subsets in those complete orbits.
Their sum therefore equals eight times the representative count.
For instance, prefix $[2,110]$ has 73 raw propagation exclusions.
None of these 73 subsets is canonical, so the weighted propagation entry
for that row is zero. The canonical classification totals
match three imported CPU records and one hybrid record. The sample provides
no direct replay test of short orbits. Short-orbit correctness is supported
here by the symmetry argument and total-count checks, and targeted execution
checks remain a useful additional verification task.

\begin{table}[ht]
\centering\small
\caption{Separate $k=8$ replay. Raw and representative columns refer to the
tested prefixes. Weighted columns refer to the representatives' complete
orbits, which extend outside those prefixes.}\label{tab:samples}
\begin{tabular}{@{}lrrrr@{}}\toprule
Prefix & Raw tested & Canonical reps. & Weighted first & Weighted prop.\\\midrule
$[0,110]$ &12\,376&5\,005&39\,176&864\\
$[0,106]$ &54\,264&27\,132&209\,888&7\,168\\
$[0,102]$ &177\,100&100\,947&771\,888&35\,688\\
$[2,110]$ &12\,376&3\,003&24\,024&0\\\midrule
Total &256\,116&136\,087&1\,044\,976&43\,720\\\bottomrule
\end{tabular}
\end{table}

The hybrid wrapper compares periodic CUDA exclusions and every reported stall
with CPU propagation. The saved $k=8$ records contain 5\,306\,994\,708 CUDA
branches and 8\,214\,778 CPU comparisons, approximately 0.155\%, with no
reported mismatch. The record audit and sampled execution checks support
the larger candidates, while complete separate replay remains outstanding.

\end{document}